\documentclass[11pt]{amsart}

\usepackage[margin=0.90in]{geometry}
\usepackage{amsmath, amssymb, amsthm}
\usepackage{graphicx}
\usepackage{hyperref}
\usepackage{physics}
\usepackage{setspace}
\usepackage{mathdots}

\title[Phase Retrieval from Power-Generated Samples]
{Phase Retrieval from Power-Generated Samples:
Characterizations and Sharp Bounds for Real Spectra}

\author{Reza Rajaei}
\address{University of Oklahoma, Norman, OK}
\email{reza.rajaei-1@ou.edu}

\date{}

\newtheorem{theorem}{Theorem}
\newtheorem{lemma}{Lemma}
\newtheorem{proposition}{Proposition}

\DeclareMathOperator{\spa}{span}

\begin{document}

\begin{abstract}
In this note, we investigate the phase retrieval problem for
sets of the form $\{A^i b:i\in K\}$, where
$A\in\mathbb R^{d\times d}$ has only real eigenvalues,
$b\in\mathbb R^d$, and $K$ is a finite subset of the
nonnegative integers. We first establish necessary and
sufficient conditions on $A$ and $b$ for phase retrieval
to be possible in the diagonalizable case. We obtain two
sharp sampling bounds, $2d-1$ and $4d-5$, under appropriate
assumptions on the eigenvalues of $A$ and the vector $b$.
We then extend these bounds to matrices that are not
necessarily diagonalizable by considering their Jordan
decompositions. Our construction also addresses a question
raised by Hagedorn concerning the sharpness of a bound on
the number of zeros in real linear recurrence sequences.
\end{abstract}

\maketitle
\vspace{-2.5em}
\section*{Introduction}

As defined in \cite{balan2006signal}, a set of vectors
$\{x_i\}_{i=1}^M$ in $\mathbb R^d$ does phase retrieval
if, for any two vectors $x$ and $y$ for which we have
\[
|\langle x,x_i\rangle|=|\langle y,x_i\rangle|
\]
for all $i=1,2,\ldots,M$, it follows that $x=cy$,
where $c$ is either $1$ or $-1$. Throughout this note,
$d$ is an integer greater than or equal to $2$.
The phase retrieval problem (or phaseless reconstruction)
has been investigated by many; for example, see
\cite{botelho2016phase}, \cite{bahmanpour2015phase},
and \cite{balan2006signal}. However, in this note, we
focus on sets generated by a real vector $b\in\mathbb R^d$
and consecutive or arbitrarily selected powers of a real
matrix $A\in\mathbb R^{d\times d}$, namely
$\{b,Ab,A^2b,\ldots,A^nb\}$ or $\{A^ib:i\in K\}$,
where $K$ is a finite subset of $\mathbb N\cup\{0\}$.
This idea of collecting samples from an evolution of the
initial data state was introduced by Aldroubi et al. in
\cite{aldroubi2013dynamical} and has been further examined
in \cite{aldroubi2017dynamical}. More related works on
phase retrieval in dynamical sampling can be found in
\cite{beinert2023phase,beinert2021polarization,
aldroubi2020phaseless}. Furthermore, a similar problem
involving norm retrieval in dynamical sampling has been
investigated in \cite{bozkurt2023norm}.

There is a simple characterization of sets of vectors
that yield phase retrieval in \cite{balan2006signal}
as follows:

A set of vectors $\{x_i\}_{i=1}^M$ in $\mathbb R^d$
yields phase retrieval if and only if, for any index
set $I\subseteq\{1,2,\ldots,M\}$, either
$\spa\{x_i:i\in I\}=\mathbb R^d$ or
$\spa\{x_i:i\in I^c\}=\mathbb R^d$.
This is called the complement property.

Hence, a natural question is to determine the conditions
on $A$ and $b$ under which there exists a finite set
$K\subseteq\mathbb N\cup\{0\}$ such that
$\{A^ib:i\in K\}$ yields phase retrieval. Another natural
question is how large $|K|$ must be to guarantee phase
retrieval under these conditions.

In this note, we first investigate these questions for
matrices that are diagonalizable over $\mathbb R$ and
establish necessary and sufficient conditions for phase
retrieval to be possible. We also obtain two sharp bounds,
$2d-1$ and $4d-5$, on the number of samples required to
guarantee phase retrieval under appropriate assumptions
on the eigenvalues of $A$ and the vector $b$. Furthermore,
by considering Jordan decompositions, we extend these
bounds to matrices with real eigenvalues that are not
necessarily diagonalizable.

Interestingly, our investigation of the sharpness of
these bounds leads to a connection with real linear
recurrence sequences. In particular, our construction
addresses a question raised by Hagedorn in
\cite{hagedorn2005zeros} concerning the sharpness of a
bound on the number of zeros in such sequences.

\section*{A Few Observations}
 It is easy to see that if $\{x_i\}_{i=1}^M$ in ${\mathbb R}^d$ does not span ${\mathbb R}^d$, or equivalently $\{x_i\}_{i=1}^M$ is not a frame, then $\{x_i\}_{i=1}^M$ cannot do phase retrieval (take $x \neq 0$ and $2x$ from the orthogonal complement of $\spa\{x_i, 1 \leq i \leq M\}$). Hence, we assume that $\{x_i\}_{i=1}^M$ is a frame in ${\mathbb R}^d$. We now prove a useful lemma. 

 \begin{lemma}\label{lem: handy}
     Suppose $\{b, Ab, A^2b, A^3b, ..., A^nb \}$, where $ b \in \mathbb R^d $ and $A \in \mathbb R^{d \times d}$, does phase retrieval. Then

$$\rank \{b, Ab, A^2b, A^3b, ..., A^{d-1}b \}=d.$$
 \end{lemma}
\begin{proof}
Since $\{b, Ab, A^2b, A^3b, ..., A^nb \}$ does phase retrieval, it spans $\mathbb R^d$. Hence,$$\rank\{b, Ab, A^2b, A^3b, ..., A^nb \}=d.$$ Now, the claim follows from the fact that if $A^rb$ is a linear combination of $b, ..., A^{r-1}b$, then $A^{r+1}b$ is also a linear combination of $b, ..., A^{r-1}b$.
\end{proof}

Since the core idea behind this note relies on Descartes' rule of signs, we state this theorem as a lemma without proof.

\begin{lemma}
    (Descartes' rule of signs) Assume that the nonzero terms of a single-variable polynomial with real coefficients are ordered by descending variable exponent. Then, the number of positive roots of the polynomial, counted with multiplicity, is either equal to the number of sign changes between consecutive (nonzero) coefficients, or is less than it by an even number.
\end{lemma}

From this point on, we restrict the problem to matrices that are diagonalizable over $\mathbb R$. Consider the set $\{b, Ab, A^2b, A^3b, ..., A^nb \}$, where $A$ is diagonalizable over $\mathbb R$; $A=B^{-1}DB$. Then $A^i=B^{-1}D^iB$ for each $i \in \{ 1, 2, ..., n\}$. Moreover, we know that $\{b, B^{-1}DBb, B^{-1}D^2Bb, ..., B^{-1}D^nBb \}$ does phase retrieval if and only if $\{Bb, DBb, D^2Bb, ..., D^nBb \}$  does phase retrieval. $D=\operatorname{diag}(\lambda_1,\ldots,\lambda_d)$ is a diagonal matrix.
Also, let us assume

$$Bb = \begin{pmatrix}
c_1 \\
\vdots \\
c_d
\end{pmatrix}.$$

Then, 

$$\{Bb, DBb, D^2Bb, ..., D^nBb \}=\left\{\begin{pmatrix}
c_1 \\
\vdots \\
c_d
\end{pmatrix}, \begin{pmatrix}
\lambda_1c_1 \\
\vdots \\
\lambda_dc_d
\end{pmatrix}, \begin{pmatrix}
\lambda_1^2c_1 \\
\vdots \\
\lambda_d^2c_d
\end{pmatrix}, ..., \begin{pmatrix}
\lambda_1^nc_1 \\
\vdots \\
\lambda_d^nc_d
\end{pmatrix}\right\}.$$

However, the latter set does phase retrieval if and only if it satisfies the complement property, which is a determinant-related property in the sense that if we divide a row (or a column) of the matrix whose columns are 

$$\left\{\begin{pmatrix}
c_1 \\
\vdots \\
c_d
\end{pmatrix}, \begin{pmatrix}
\lambda_1c_1 \\
\vdots \\
\lambda_dc_d
\end{pmatrix}, \begin{pmatrix}
\lambda_1^2c_1 \\
\vdots \\
\lambda_d^2c_d
\end{pmatrix}, ..., \begin{pmatrix}
\lambda_1^nc_1 \\
\vdots \\
\lambda_d^nc_d
\end{pmatrix}\right\}$$

by a nonzero constant, the complement property is not affected. So, the latter set does phase retrieval if and only if the set 
$$\left\{\begin{pmatrix}
1 \\
\vdots \\
1
\end{pmatrix}, \begin{pmatrix}
\lambda_1 \\
\vdots \\
\lambda_d
\end{pmatrix}, \begin{pmatrix}
\lambda_1^2 \\
\vdots \\
\lambda_d^2
\end{pmatrix}, ..., \begin{pmatrix}
\lambda_1^n \\
\vdots \\
\lambda_d^n
\end{pmatrix}\right\}$$

does phase retrieval. Note that we have assumed that none of $c_1, ..., c_d$ is zero because otherwise the set does not span $\mathbb R^d$ and cannot do phase retrieval. Now, we summarize the observation above as a proposition. 

\begin{proposition}\label{pro: x}
    In $\{b, Ab, A^2b, A^3b, ..., A^nb \}$, where $ b \in \mathbb R^d $,  $A \in \mathbb R^{d \times d}$, and $A$ is diagonalizable over $\mathbb R$; $A=B^{-1}DB$ and $\lambda_1, ..., \lambda_d$ are the diagonal entries of $D$, if $Bb$ has no zero entries, then $\{b, Ab, A^2b, A^3b, ..., A^nb \}$ does phase retrieval if and only if the set 

$$\left\{\begin{pmatrix}
1 \\
\vdots \\
1
\end{pmatrix}, \begin{pmatrix}
\lambda_1 \\
\vdots \\
\lambda_d
\end{pmatrix}, \begin{pmatrix}
\lambda_1^2 \\
\vdots \\
\lambda_d^2
\end{pmatrix}, ..., \begin{pmatrix}
\lambda_1^n \\
\vdots \\
\lambda_d^n
\end{pmatrix}\right\}$$

does phase retrieval. Moreover, if $Bb$ has zero entries, $\{b, Ab, A^2b, A^3b, ..., A^nb \}$ does not do phase retrieval.
\end{proposition}

By Proposition \ref{pro: x}, it is easy to show that if a diagonalizable matrix $A$ has an eigenvalue equal to $0$, say $\lambda_1 =0$, then the set $\{b, Ab, A^2b, A^3b, ..., A^nb \}$ does not do phase retrieval because the partition

$$\left\{\begin{pmatrix}
1 \\
\vdots \\
1
\end{pmatrix}\right\} \cup \left\{ \begin{pmatrix}
0 \\
\vdots \\
\lambda_d
\end{pmatrix}, \begin{pmatrix}
0 \\
\vdots \\
\lambda_d^2
\end{pmatrix}, ..., \begin{pmatrix}
0 \\
\vdots \\
\lambda_d^n
\end{pmatrix}\right\}$$

does not satisfy the complement property. Hence, we will only consider diagonalizable matrices with non-zero eigenvalues in our main results. 

At this point, we prove a generalization of Vandermonde matrices, which is the core of our main results. 

\begin{lemma}\label{lem:detnonzero}
    If $0< x_1< x_2< ...< x_n$, and $a_1< a_2< ... <a_n$, where $a_1, a_2, ..., a_n$ are non-negative integers, then 
$$\det
\begin{pmatrix}
   x_1^{a_1}    & x_1^{a_2}  & \cdots & x_1^{a_n} \\
   x_2^{a_1}    & x_2^{a_2}  & \cdots & x_2^{a_n} \\
   x_3^{a_1}    & x_3^{a_2}  & \cdots & x_3^{a_n} \\
  \vdots & \vdots & \vdots & \vdots \\
  x_n^{a_1}    & x_n^{a_2}  & \cdots & x_n^{a_n}
\end{pmatrix} \neq 0.$$
\end{lemma}

\begin{proof}
 Suppose that the determinant is zero. Then, there are coefficients $c_1, ...,c_n$, not all zero, such that the polynomial $c_1X^{a_1}+...+c_nX^{a_n}$ is zero for $x_1, ..., x_n$, which is impossible by Descartes' rule of signs because this rule states that  $c_1X^{a_1}+...+c_nX^{a_n}$ can have at most $n-1$ positive roots.  
\end{proof}

\section*{Preliminary Results }
In this section, we state and prove several preliminary results. These results, most of which are direct corollaries of Lemma \ref{lem:detnonzero}, determine how many samples for a diagonalizable matrix over $\mathbb R$ are needed to guarantee phase retrieval. They also determine whether or not phase retrieval is possible when a real vector and a diagonalizable matrix over $\mathbb R$ are given. 

\begin{theorem}\label{thm: 1}
    If $A \in \mathbb R^{d \times d}$ is a diagonalizable matrix over $\mathbb R$; $A=B^{-1}DB$, with $d$ distinct positive eigenvalues and $b \in \mathbb R^d$ such that $Bb$ has no zero entries, then the set 
 
 $$\{b, Ab, A^2b, A^3b, ..., A^{2d-2}b \}$$
 
 does phase retrieval. Moreover, if $Bb$ has zero entries, $\{b, Ab, A^2b, A^3b, ..., \}$ does not do phase retrieval.
\end{theorem}

\begin{proof}
Note that the set  $\{b, Ab, A^2b, A^3b, ..., A^{2d-2}b \}$ has $2d-1$ elements. Therefore, one of the two sets of any partition has at least $d$ elements. Now, the claim follows from Proposition \ref{pro: x} and Lemma \ref{lem:detnonzero}. To prove the second part of the theorem, note that if an entry of $$Bb = \begin{pmatrix}
c_1 \\
\vdots \\
c_d
\end{pmatrix}$$ is zero, then the collection $$\left\{\begin{pmatrix}
c_1 \\
\vdots \\
c_d
\end{pmatrix}, \begin{pmatrix}
\lambda_1c_1 \\
\vdots \\
\lambda_dc_d
\end{pmatrix}, \begin{pmatrix}
\lambda_1^2c_1 \\
\vdots \\
\lambda_d^2c_d
\end{pmatrix}, ..., \begin{pmatrix}
\lambda_1^nc_1 \\
\vdots \\
\lambda_d^nc_d
\end{pmatrix}\right\}$$

does not span $\mathbb R^d$ since a row of the matrix whose columns are the vectors above is entirely zero.
\end{proof}

Please note that Theorem \ref{thm: 1} was obtained in \cite{aldroubi2020phaseless} (see Remark $3.6$).

Following the argument before Proposition \ref{pro: x}, note that if $A$ in Theorem \ref{thm: 1} has a repeated eigenvalue, then the set $\{b, Ab, A^2b, A^3b, ..., \}$ does not yield phase retrieval simply because a set of vectors such as

$$\left\{\begin{pmatrix}
1 \\
1\\
\vdots \\
\end{pmatrix}, \begin{pmatrix}
\lambda \\
\lambda \\
\vdots \\
\end{pmatrix}, \begin{pmatrix}
\lambda^2 \\
\lambda^2 \\
\vdots \\
\end{pmatrix}, ..., \begin{pmatrix}
\lambda^{d-1} \\
\lambda^{d-1} \\
\vdots \\
\end{pmatrix}\right\}$$

is not of rank $d$, which violates Lemma \ref{lem: handy}. We summarize this fact as a theorem. 

\begin{theorem}\label{thm; 2}
    If $A \in \mathbb R^{d \times d}$ is a diagonalizable matrix over $\mathbb R$; $A=B^{-1}DB$, such that it has a repeated eigenvalue, then for any $b \in \mathbb R^d$, the set $\{b, Ab, A^2b, A^3b, ..., \}$ does not do phase retrieval.
\end{theorem}

Now assume that we have the set $\{A^{n_1}b, ..., A^{n_m}b\}$, where $n_1, ..., n_m$ are non-negative integers in increasing order. Under the same setting as that of Proposition \ref{pro: x}, $\{A^{n_1}b, ..., A^{n_m}b\}$ does phase retrieval if and only if $\{ D^{n_1}Bb, ..., D^{n_m}Bb \}$ does phase retrieval. Mimicking the argument before Proposition \ref{pro: x} gives us an analogue of Proposition \ref{pro: x} as follows:

\begin{proposition}\label{pro: y}
    In $\{A^{n_1}b, ..., A^{n_m}b\}$, where $ b \in \mathbb R^d $,  $A \in \mathbb R^{d \times d}$, and $A$ is diagonalizable over $\mathbb R$; $A=B^{-1}DB$ and $\lambda_1, ..., \lambda_d$ are the diagonal entries of $D$, if $Bb$ has no zero entries, then $\{A^{n_1}b, ..., A^{n_m}b\}$ does phase retrieval if and only if the set 

$$\left\{\begin{pmatrix}
\lambda_1 ^{n_1} \\
\vdots \\
\lambda_d^{n_1}
\end{pmatrix},  ..., \begin{pmatrix}
\lambda_1^{n_m} \\
\vdots \\
\lambda_d^{n_m}
\end{pmatrix}\right\}$$

does phase retrieval. Moreover, if $Bb$ has zero entries, $\{A^{n_1}b, ..., A^{n_m}b\}$ does not do phase retrieval.
\end{proposition}

Combining Proposition \ref{pro: y} with Lemma \ref{lem:detnonzero} yields another theorem. 

\begin{theorem}\label{thm: 3}
    If $A \in \mathbb R^{d \times d}$ is a diagonalizable matrix over $\mathbb R$; $A=B^{-1}DB$, with $d$ distinct positive eigenvalues and $b \in \mathbb R^d$ such that $Bb$ has no zero entries, then the set $\{ A^i b : i \in K\}$ does phase retrieval if $|K| \geq 2d-1.$ Moreover, if $Bb$ has zero entries,  $\{ A^i b :  i \in K\}$ does not do phase retrieval regardless of how large $|K|$ is, where $K$ is a finite subset of $\mathbb N \cup \{0\}.$

\end{theorem}

\begin{proof}
    Since $|K| \geq 2d-1$, one of the two sets of any partition has at least $d$ elements. Now, apply Lemma \ref{lem:detnonzero}. 
\end{proof}

At this stage, we are ready to extend our results to diagonalizable matrices that may have negative eigenvalues.  

\begin{theorem}\label{thm: 4}
    If $A \in \mathbb R^{d \times d}$ is a diagonalizable matrix over $\mathbb R$; $A=B^{-1}DB$, with $d$ real non-zero eigenvalues whose absolute values are distinct and $b\in \mathbb R^d$ such that $Bb$ has no zero entries, then the set 
 
 $$\{b, Ab, A^2b, A^3b, ..., A^{4d-4}b \}$$
 
 does phase retrieval. Moreover, if $Bb$ has zero entries, $\{b, Ab, A^2b, A^3b, ..., \}$ does not do phase retrieval. 
\end{theorem}

\begin{proof}
    Assume that $\lambda_1, ..., \lambda_d$ are the eigenvalues. The sample set above has $2d-1$ even exponents, so one of the two subsets of a partition has at least $d$ even exponents, say $a_1, ..., a_d$. By Lemma \ref{lem:detnonzero}, we know that

 $$ \det
\begin{pmatrix}
   \lambda_1^{a_1}    & \cdots & \lambda_1^{a_d} \\
    \\
      
  \vdots & \vdots & \vdots \\
  \lambda_d^{a_1}    & \cdots & \lambda_d^{a_d}
\end{pmatrix}=
\det \begin{pmatrix}
   |\lambda_1|^{a_1}    & \cdots & |\lambda_1|^{a_d} \\
    \\
      
  \vdots & \vdots & \vdots \\
  |\lambda_d|^{a_1}    & \cdots & |\lambda_d|^{a_d}
\end{pmatrix}\neq 0,$$

which implies that the set $\{b, Ab, A^2b, A^3b, ..., A^{4d-4}b \}$ satisfies the complement property. 
\end{proof}

In a similar way to that in Theorem \ref{thm; 2}, if $A$ has eigenvalues with the same absolute values, say $\lambda_1=\lambda$ and $\lambda_2=-\lambda$, then the set $\{b, Ab, A^2b, A^3b, ..., \}$ does not do phase retrieval because a partition such as 

$$\left\{\begin{pmatrix}
1 \\
1\\
\vdots \\
\end{pmatrix}, \begin{pmatrix}
\lambda^2 \\
\lambda^2 \\
\vdots \\
\end{pmatrix}, ... \right\} \cup
\left\{\begin{pmatrix}
\lambda \\
-\lambda\\
\vdots \\
\end{pmatrix}, \begin{pmatrix}
\lambda ^3 \\
-\lambda^3 \\
\vdots \\
\end{pmatrix}, ... \right\}$$

does not satisfy the complement property. Note that neither of the sets spans $\mathbb R^d.$ We summarize this as a theorem. 

\begin{theorem}\label{thm: 5}
    If $A \in \mathbb R^{d \times d}$ is a diagonalizable matrix over $\mathbb R$; $A=B^{-1}DB$, such that it has eigenvalues with the same absolute value, then for any $b \in \mathbb R^d$, the set $\{b, Ab, A^2b, A^3b, ..., \}$ does not do phase retrieval.
\end{theorem}

We also have a similar theorem to Theorem \ref{thm: 3}.

\begin{theorem}\label{thm: 6}
    If $A \in \mathbb R^{d \times d}$ is a diagonalizable matrix over $\mathbb R$; $A=B^{-1}DB$, with $d$ non-zero eigenvalues whose absolute values are distinct and $b \in \mathbb R^d$ such that $Bb$ has no zero entries, then the set $\{ A^i b : i \in K\}$ does phase retrieval if $|K| \geq 4d-3.$ Moreover, if $Bb$ has zero entries,  $\{ A^i b : i \in K\}$ does not do phase retrieval regardless of how large $|K|$ is, where $K$ is a finite subset of $\mathbb N \cup \{0\}.$
\end{theorem}

\begin{proof}
    Consider a partition of $K$ and $\lambda_1, ..., \lambda_d$ as in the proof of Theorem \ref{thm: 4}. Since $|K| \geq 4d-3$, one of the two subsets has at least $d$ exponents of the same parity. First, assume that one of the subsets has $d$ even exponents, say $a_1, ..., a_d$. As in the proof of Theorem \ref{thm: 4}, we know that
    $$ \det
\begin{pmatrix}
   \lambda_1^{a_1}    & \cdots & \lambda_1^{a_d} \\
    \\
      
  \vdots & \vdots & \vdots \\
  \lambda_d^{a_1}    & \cdots & \lambda_d^{a_d}
\end{pmatrix}=
\det\begin{pmatrix}
   |\lambda_1|^{a_1}    & \cdots & |\lambda_1|^{a_d} \\
    \\
      
  \vdots & \vdots & \vdots \\
  |\lambda_d|^{a_1}    & \cdots & |\lambda_d|^{a_d}
\end{pmatrix}\neq 0.$$

Now, the claim follows from Proposition \ref{pro: y}.
On the other hand, assume that one of the subsets has $d$ odd exponents, say $b_1, ..., b_d$. Then, 
    $\det
\begin{pmatrix}
   \lambda_1^{b_1}    & \cdots & \lambda_1^{b_d} \\
    \\
      
  \vdots & \vdots & \vdots \\
  \lambda_d^{b_1}    & \cdots & \lambda_d^{b_d}
\end{pmatrix}$ is either equal to $\det\begin{pmatrix}
   |\lambda_1|^{b_1}    & \cdots & |\lambda_1|^{b_d} \\
    \\
      
  \vdots & \vdots & \vdots \\
  |\lambda_d|^{b_1}    & \cdots & |\lambda_d|^{b_d}
\end{pmatrix}$ or $-\det\begin{pmatrix}
   |\lambda_1|^{b_1}    & \cdots & |\lambda_1|^{b_d} \\
    \\
      
  \vdots & \vdots & \vdots \\
  |\lambda_d|^{b_1}    & \cdots & |\lambda_d|^{b_d}
\end{pmatrix}$, both of which are non-zero. This shows that the complement property is met. 
\end{proof}
\section*{Main Results and Examples}
Suppose $m(d)$ is the smallest number such that for every $A \in \mathbb R^{d \times d}$, which is a diagonalizable matrix over $\mathbb R$; $A=B^{-1}DB$, with $d$ non-zero eigenvalues whose absolute values are distinct and every $b \in \mathbb R^d$ such that $Bb$ has no zero entries, the set $\{ A^i b : i \in K\}$ does phase retrieval whenever $|K| \geq m(d),$ where $K$ is a finite subset of $\mathbb N \cup \{0\}.$

Due to the complement property, a minimum of $2d-1$ vectors in $\mathbb R^d$ are required to yield phase retrieval. Therefore, under the assumptions of Theorem \ref{thm: 1}, the bound we obtained in Theorem \ref{thm: 1} is sharp. However, we claim that $m(d) > 2d$, for $d \geq 4$. As an explicit example, take $d=6$ and  let $\lambda_i$'s, where $i=1, 2, \cdots ,6$, be the real roots of $6x^8-25x^6+85x^2+x-66=0.$ Assume that $A$ is a diagonal matrix whose diagonal entries are the real roots and $b=(1,1,1,1,1,1)^T$. Then the partition

$$\{b, Ab,A^2b, A^6b,A^7b,A^8b\} \cup \{A^3b, A^4b,A^5b, A^9b,A^{10}b,A^{11}b\}$$ 

does not satisfy the complement property because of the way we constructed the diagonal entries. Note that the exponents in the two sets are related via $x \to x+3$ in a one-to-one way. This example was given in an online discussion; see \cite{rajaei2025vandermonde}. 

\begin{theorem}
    For every $d \geq 4,$ we have $m(d) > 2d.$
\end{theorem}
\begin{proof}
    First, suppose that $d$ is even; $d=2r$. Consider the polynomial

    $$p_{\epsilon}(x)=(x^2-1)(x^2-4) \cdots (x^2-r^2)+ \epsilon (x+x^3+ \cdots +x^{2r-3}).$$

    For sufficiently small nonzero values of $\epsilon$, $p_{\epsilon}(x)$ has $d$ real roots of distinct absolute values because $p_{\epsilon}(x)-p_{\epsilon}(-x)=2\epsilon(x+x^3+ \cdots +x^{2r-3})$. Now, assume that  $A$ is a diagonal matrix whose diagonal entries are the real roots of $p_{\epsilon}(x)$ and $b=(1,\cdots,1)^T$.

    Then the partition

$$\{b, Ab, A^2b, \cdots,A^{2r-3}b, A^{2r-2}b, A^{2r}b\} \cup \{A^{2r+1}b, A^{2r+2}b, A^{2r+3}b, \cdots,A^{4r-2}b, A^{4r-1}b, A^{4r+1}b\}$$ 

does not satisfy the complement property because of the way we constructed the diagonal entries. Note that the two sets are related via $x \to x+ (2r+1)$ in a one-to-one way.

Second, suppose $d$ is odd; $d=2r+1$. Consider the polynomial

    $$p_{\epsilon}(x)=(x^2-1)(x^2-4) \cdots (x^2-r^2)+ \epsilon (x+x^3+ \cdots+x^{2r-3}+ x^{2r+1}).$$
For sufficiently small nonzero values of $\epsilon$, $p_{\epsilon}(x)$ has $d$ real roots of distinct absolute values because $p_{\epsilon}(x)-p_{\epsilon}(-x)=2\epsilon(x+x^3+ \cdots+ x^{2r-3}+x^{2r+1})$. Now, assume that  $A$ is a diagonal matrix whose diagonal entries are the real roots of $p_{\epsilon}(x)$ and $b=(1,\cdots,1)^T$.

    Then the partition

    $$\{b, Ab, A^2b, \cdots,A^{2r-2}b, A^{2r}b, A^{2r+1}b\} \cup \{A^{2r+2}b, A^{2r+3}b, A^{2r+4}b, \cdots,A^{4r}b, A^{4r+2}b, A^{4r+3}b\}$$

    does not satisfy the complement property because of the way we constructed the diagonal entries. Note that the two sets are related via $x \to x+ (2r+2)$ in a one-to-one way.
\end{proof}
 
 At this point, we show that the bound in Theorem \ref{thm: 6} can be improved to $4d-5$. To prove that, we first need a generalization of Descartes' rule of signs. A proof of this generalized version can be found in \cite{polya1976problems}. 
\begin{lemma} \label{lem: generalized}
    (Generalized Descartes' rule of signs)
Let $\alpha_1<\alpha_2<\cdots<\alpha_n$ be real numbers
and let $c_1,\ldots,c_n$ be nonzero real coefficients.
Then the number of real zeros, counted with multiplicity,
of the function
\[
F(t)=\sum_{i=1}^{n}c_i e^{\alpha_i t}
\]
is at most the number of sign changes in the sequence
$(c_1,\ldots,c_n)$.

\end{lemma}

\begin{theorem} \label{thm: 8}
    If $A \in \mathbb R^{d \times d}$ is a diagonalizable matrix over $\mathbb R$; $A=B^{-1}DB$, with $d$ non-zero eigenvalues whose absolute values are distinct and $b \in \mathbb R^d$ such that $Bb$ has no zero entries, then the set $\{ A^i b : i \in K\}$ does phase retrieval if $|K| \geq 4d-5.$ Moreover, if $Bb$ has zero entries,  $\{ A^i b : i \in K\}$ does not do phase retrieval regardless of how large $|K|$ is, where $K$ is a finite subset of $\mathbb N \cup \{0\}.$
\end{theorem}

\begin{proof}
    Consider a partition of $K$ and $\lambda_1, ..., \lambda_d$ as in the proof of Theorem \ref{thm: 4}, where $0 < |\lambda_1| < \cdots < |\lambda_d|$. Since $K$ has at least $4d-5$ elements, one of the sets of the partition, say $K_1$, has at least $2d-2$ elements. Now, assume that the corresponding set of vectors having at least $2d-2$ elements does not span $\mathbb R^d$. Therefore, there are real numbers $c_1, \cdots, c_d$, not all zero, and an expression

    $$p(t)=c_1(\lambda_1)^{t}+ \cdots +c_{d}(\lambda_d)^t$$

    such that $p(t)=0$ for $t \in K_1$. 

    Therefore, 

    $$p(t)= c_1(\operatorname{sgn}(\lambda_1))^t e^{\ln |\lambda_1|t} +\cdots+ c_d(\operatorname{sgn}(\lambda_d))^t e^{\ln |\lambda_d|t}. $$

    Splitting the zeros of $p(t)$ into even and odd sets, we get two sets of coefficients $(a_1, \cdots, a_d)$ and $(b_1, \cdots, b_d)$ such that $a_i$ is either $b_i$ or $-b_i$ for each $1 \leq i \leq d$. In fact, $a_i=c_i$ and $b_i=c_i(\operatorname{sgn}(\lambda_i)).$ Note that we already know that $K_1$ has to have exactly $d-1 $ even elements and $d-1$ odd elements. By Lemma \ref{lem: generalized}, the number of sign changes in $(a_1, \cdots, a_d)$ is $d-1$, so we conclude that the number of sign changes in $(b_1, \cdots, b_d)$ is $d-1$, which implies all $\lambda_i's$ are of the same sign. This contradicts the claim that the set having $2d-2$ elements does not span $\mathbb R^d$. 
\end{proof}

We now prove that $4d-5$ in Theorem \ref{thm: 8} is the sharp bound in the sense that there is a set $K$ with $4d-6$ elements such that phase retrieval is not possible under the setting of Theorem \ref{thm: 8}. 

\begin{theorem} \label{thm: sharp}
    $4d-5$ in Theorem \ref{thm: 8} is the sharp bound.
\end{theorem}

\begin{proof}
    We prove this theorem when $d=5$. The proof for every $d \geq 2$ follows from the exact same argument. 
    We first show that there are non-zero real numbers $c_2,c_3,c_4,c_5$, and distinct real numbers $x_2,x_3,x_4,x_5 >1$ such that the expression

    $$p(t)=1+c_2x_2^t+c_3x_3^t+c_4x_4^t+c_5x_5^t$$

    has 4 ($d-1$ in general) distinct positive real roots and

    $$p(t)-2=-1+c_2x_2^t+c_3x_3^t+c_4x_4^t+c_5x_5^t$$

    has 3 ($d-2$ in general) distinct positive real roots.

    To construct such $p(t)$, suppose that $x_i=e^{i-1}$, for $2 \leq i \leq 5$. So, 
    $$p(t)=1+c_2(e^t)+c_3(e^t)^2+c_4(e^t)^3+c_5(e^t)^4.$$
    
    Hence, constructing such $p(t)$ is equivalent to finding a polynomial $p(x)=1+c_2x+c_3x^2+c_4x^3+c_5x^4$ such that it has $4$ distinct real roots greater than $1$ and $p(x)-2$ has 3 distinct real roots greater than 1. We can easily construct such a polynomial. For example, take:
    $$p(x)=(1-\frac{x}{2})(1-\frac{x}{3})(1-\frac{x}{100})(1-\frac{x}{200}).$$

    Obviously, $x=2,3,100, 200$ are the roots of $p(x)$, and $p(2.5)-2<0$, $p(10)-2>0$, $p(101)-2<0$, and $p(1000)-2>0$, which implies that $p(x)-2$ has 3 real roots greater than 1. Moreover, note that Descartes' rule of signs guarantees that none of $c_2, c_3,c_4,c_5$  is zero. 

    Now, without loss of generality, we assume that there are non-zero real numbers $c_2,c_3,c_4,c_5$, and distinct real numbers $x_2,x_3,x_4,x_5 >1$ such that

    $$p(t)=1+c_2x_2^t+c_3x_3^t+c_4x_4^t+c_5x_5^t$$

    has 4 distinct positive real roots, namely $t_1,t_2,t_3,t_4$, and

    $$p(t)-2=-1+c_2x_2^t+c_3x_3^t+c_4x_4^t+c_5x_5^t$$

    has 3 distinct positive real roots, namely $t_5,t_6,t_7$. 
 Let us
 define $F:\mathbb R^4 \times (0,\infty)^4 \times \mathbb R^7 \to \mathbb R^7$ by
\[
F(w_1,w_2,w_3,w_4,y_1,y_2,y_3,y_4,z_1,\cdots,z_7)
=
\begin{pmatrix}
1+w_1y_1^{z_1}+w_2y_2^{z_1}+w_3y_3^{z_1}+w_4y_4^{z_1}\\
1+w_1y_1^{z_2}+w_2y_2^{z_2}+w_3y_3^{z_2}+w_4y_4^{z_2}\\
1+w_1y_1^{z_3}+w_2y_2^{z_3}+w_3y_3^{z_3}+w_4y_4^{z_3}\\
1+w_1y_1^{z_4}+w_2y_2^{z_4}+w_3y_3^{z_4}+w_4y_4^{z_4}\\
-1+w_1y_1^{z_5}+w_2y_2^{z_5}+w_3y_3^{z_5}+w_4y_4^{z_5}\\
-1+w_1y_1^{z_6}+w_2y_2^{z_6}+w_3y_3^{z_6}+w_4y_4^{z_6}\\
-1+w_1y_1^{z_7}+w_2y_2^{z_7}+w_3y_3^{z_7}+w_4y_4^{z_7}
\end{pmatrix}.
\]
    Note that

    $$F(c_2,c_3,c_4,c_5,x_2,x_3,x_4,x_5, t_1, \cdots, t_7)= \mathbf{0} \in \mathbb{R}^7.$$

    The Jacobian matrix $J_F$ of $F$ with respect to the $\mathbb R^4 \times (0, \infty)^4$ side, evaluated at the point $(c_2,c_3,c_4,c_5,x_2,x_3,x_4,x_5, t_1, \cdots, t_7),$ is

    \[
J_F=
\begin{pmatrix}
x_2^{t_1}&x_3^{t_1}&x_4^{t_1}&x_5^{t_1}&
c_2t_1x_2^{t_1-1}&c_3t_1x_3^{t_1-1}&
c_4t_1x_4^{t_1-1}&c_5t_1x_5^{t_1-1}\\
x_2^{t_2}&x_3^{t_2}&x_4^{t_2}&x_5^{t_2}&
c_2t_2x_2^{t_2-1}&c_3t_2x_3^{t_2-1}&
c_4t_2x_4^{t_2-1}&c_5t_2x_5^{t_2-1}\\
\vdots&\vdots&\vdots&\vdots&
\vdots&\vdots&\vdots&\vdots\\
x_2^{t_7}&x_3^{t_7}&x_4^{t_7}&x_5^{t_7}&
c_2t_7x_2^{t_7-1}&c_3t_7x_3^{t_7-1}&
c_4t_7x_4^{t_7-1}&c_5t_7x_5^{t_7-1}
\end{pmatrix}.
\]

We claim $J_F$ is of rank 7. Suppose that $J_F$ is not of rank 7. Then, there should be real numbers $a_1, \cdots, a_7$, not all zero, such that both $g(x)=\sum_{i=1}^7a_ix^{t_i}$ and $g'(x)=\sum_{i=1}^7a_it_ix^{t_i-1}$ are zero when $x=x_2,x_3,x_4,x_5$. This means that $g(x)$ has at least 8 positive real roots (counting multiplicity), which is a contradiction by generalized Descartes' rule of signs. 

Since $J_F$ has rank 7, it has 7 independent columns, and we can view the variable corresponding to the remaining column as a fixed number. Suppose that our $c_2$ is that variable (the argument is the exact same for any other variable chosen to be fixed). Then, $F$ is a function from $\mathbb R^3 \times (0,\infty)^4 \times \mathbb R^7$ to $\mathbb R^7$. At this stage, we are allowed to apply the implicit function theorem since the Jacobian is invertible. Therefore, there are an open neighborhood $U$ of $t=(t_1, \cdots, t_7)$ and a continuous function $z: U \to \mathbb R^3 \times(0, \infty)^4$ such that $z(t_1, \cdots, t_7)=(c_3,c_4,c_5,x_2,x_3,x_4,x_5)$ and $F(z(t),t)=0$ for every $t \in U$. The openness of $U$ implies that there is $\epsilon>0$ such that any $(t'_1, t'_2,t'_3,t'_4,t'_5,t'_6,t'_7)$ satisfying $|t_i-t'_i| < \epsilon$ belongs to $U$. Now, for a sufficiently large $N$, we may choose integers $m_1, \cdots ,m_7$ such that

$$|t_i-\frac{m_i}{N}| < \epsilon$$
and $m_1,m_2,m_3,m_4$ are even and $m_5,m_6,m_7$ are odd. 

Now, the implicit function theorem implies that there are non-zero real numbers $c_2,c_3,c_4,c_5$, and distinct real numbers $x_2,x_3,x_4,x_5 >1$ such that

$$p(t)=1+c_2x_2^t+c_3x_3^t+c_4x_4^t+c_5x_5^t$$

has 4 positive rational roots, namely $\frac{m_1}{N}, \frac{m_2}{N}, \frac{m_3}{N}, \frac{m_4}{N}$, and

$$p(t)-2=-1+c_2x_2^t+c_3x_3^t+c_4x_4^t+c_5x_5^t$$

has 3 positive rational roots, namely $\frac{m_5}{N}, \frac{m_6}{N}, \frac{m_7}{N}.$ 

This observation implies that

$$p(t)=(-1)^t+c_2(x_2^{\frac{1}{N}})^t+c_3(x_3^{\frac{1}{N}})^t+c_4(x_4^{\frac{1}{N}})^t+c_5(x_5^{\frac{1}{N}})^t$$

has 7 positive integer roots, 4 of which are even and 3 are odd.  

    Therefore, we may assume that there are five real numbers $\lambda_1=-1, \lambda_2=x_2^{\frac{1}{N}}$, $\lambda_3=x_3^{\frac{1}{N}}$, $\lambda_4=x_4^{\frac{1}{N}},$ and $\lambda_5=x_5^{\frac{1}{N}}$ such that

    $$(\lambda_1)^t+c_2(\lambda_2)^t+c_3(\lambda_3)^t+c_4(\lambda_4)^t+c_5(\lambda_5)^t=0,$$

    for seven distinct integers $t=m_1,m_2,m_3,m_4,m_5,m_6,m_7$, where $m_1,m_2,m_3,m_4$ are even and $m_5,m_6,m_7$ are odd. Equivalently, the matrix

    \[
V=
\begin{pmatrix}
\lambda_1^{m_1} & \lambda_1^{m_2} & \lambda_1^{m_3} & \lambda_1^{m_4} & \lambda_1^{m_5} & \lambda_1^{m_6} & \lambda_1^{m_7}\\
\lambda_2^{m_1} & \lambda_2^{m_2} & \lambda_2^{m_3} & \lambda_2^{m_4} & \lambda_2^{m_5} & \lambda_2^{m_6} & \lambda_2^{m_7}\\
\lambda_3^{m_1} & \lambda_3^{m_2} & \lambda_3^{m_3} & \lambda_3^{m_4} & \lambda_3^{m_5} & \lambda_3^{m_6} & \lambda_3^{m_7}\\
\lambda_4^{m_1} & \lambda_4^{m_2} & \lambda_4^{m_3} & \lambda_4^{m_4} & \lambda_4^{m_5} & \lambda_4^{m_6} & \lambda_4^{m_7}\\
\lambda_5^{m_1} & \lambda_5^{m_2} & \lambda_5^{m_3} & \lambda_5^{m_4} & \lambda_5^{m_5} & \lambda_5^{m_6} & \lambda_5^{m_7}
\end{pmatrix}.
\]

has rank 4. Now, take $A$ to be a diagonal matrix whose diagonal entries are $\lambda_1, \cdots, \lambda_5$ and $b=(1,1,1,1,1)^T$. Then the set

$$\{ A^{m_1}b, A^{m_2}b, A^{m_3}b,A^{m_4}b,A^{m_5}b,A^{m_6}b, A^{m_7}b\}$$

does not span $\mathbb R^5.$

Therefore, the partition
$$\{ A^{m_1}b, A^{m_2}b, A^{m_3}b,A^{m_4}b,A^{m_5}b,A^{m_6}b, A^{m_7}b\} \cup \{ A^{m_1+s}b, A^{m_2+s}b, A^{m_3+s}b,A^{m_4+s}b,A^{m_5+s}b,A^{m_6+s}b, A^{m_7+s}b\}$$

for a sufficiently large positive integer $s$ does not satisfy the complement property. 

For generalization, the only nontrivial part is to construct $p(x)$ at the beginning of the proof, for which one can use $p(x)= \prod_{i=1}^{d-1}(1-\frac{x}{M^i})$ for some sufficiently large $M$, where $p(x)$ has $d-1$ real roots greater than 1 and $p(x)-2$ has $d-2$ real roots greater than 1.

\end{proof}

\section*{Connection to a Problem in Recurrence Sequences}

Our construction in the proof of Theorem \ref{thm: sharp} indicates that there exist nonzero real numbers $c_1, \cdots,c_d$ and nonzero real numbers $\lambda_1, \cdots, \lambda_d$ of distinct absolute values such that

$c_1(\lambda_1)^t+ \cdots +c_d(\lambda_d)^t$ has $2d-3$ non-negative integer zeros. This expression is closely related to the number of zeros in recurrence sequences. In fact, suppose that $S=\{a_i\}_{i=0}^\infty$ is a nonzero real recurrence sequence defined by its initial values $a_0, \cdots, a_{d-1}$ and the linear recurrence formula

$$a_j=b_1a_{j-1}+b_2a_{j-2}+ \cdots +b_da_{j-d},$$

where $j \geq d$ and $ b_d$ is not zero. Then, the characteristic polynomial of $S$ is $f_S(x)=x^d-b_1x^{d-1}- \cdots -b_{d-1}x-b_d.$

If $S$ is a nonzero real simple non-degenerate sequence of degree $d$, then

$$f_S(x)=\prod_{i=1}^d (x-\lambda_i),$$
where each $\lambda_i \in \mathbb C$ and $\frac{\lambda_i}{\lambda_j}$ is not a root of unity for $i \neq j.$

The $t-th$ term of $S$ can be expressed as $c_1(\lambda_1)^t+ \cdots +c_d(\lambda_d)^t,$ for some appropriate $c_1, \cdots, c_d.$ Therefore, the number of zeros in $S$ is equal to the number of zeros of $c_1(\lambda_1)^t+ \cdots +c_d(\lambda_d)^t.$ In \cite{hagedorn2005zeros}, Hagedorn proved that the number of zeros in such a recurrence sequence, provided that all characteristic roots are real,  is less than or equal to $2d-3$. However, he mentioned that it is not clear whether the bound $N_S \leq 2d-3$ is sharp in general. Our construction in Theorem \ref{thm: sharp} proves that this bound is actually sharp. We express this observation as a theorem. 

\begin{theorem}
    For every integer $d \geq 2$, there exists a real simple 
    non-degenerate linear recurrence sequence $S$ of degree $d$ 
    with real characteristic roots such that
    $$N_S=2d-3,$$
    where $N_S$ denotes the number of zeros in $S$.
\end{theorem}

\section*{Generalization to Jordan Blocks}
We can also generalize Theorems \ref{thm: 3} and \ref{thm: 6} to Jordan blocks. For example, assume that $\lambda \neq 0$ and $J$ is a Jordan block

\[
J=
\begin{pmatrix}
\lambda & 1 & 0 & 0\\
0 & \lambda & 1 & 0\\
0 & 0 & \lambda & 1\\
0 & 0 & 0 & \lambda
\end{pmatrix}.
\]

It is easy to see that for every $k \in \mathbb N$, we have
\[
J^k
\begin{pmatrix}
c_1\\c_2\\c_3\\c_4
\end{pmatrix}
=
\begin{pmatrix}
c_1\lambda^k+c_2k\lambda^{k-1}
+c_3\binom{k}{2}\lambda^{k-2}
+c_4\binom{k}{3}\lambda^{k-3}\\
c_2\lambda^k+c_3k\lambda^{k-1}
+c_4\binom{k}{2}\lambda^{k-2}\\
c_3\lambda^k+c_4k\lambda^{k-1}\\
c_4\lambda^k
\end{pmatrix}, 
\]

which is equal to
\[
J^k
\begin{pmatrix}
c_1\\c_2\\c_3\\c_4
\end{pmatrix}
=
\begin{pmatrix}
c_1&c_2&c_3&c_4\\
c_2&c_3&c_4&0\\
c_3&c_4&0&0\\
c_4&0&0&0
\end{pmatrix}
\begin{pmatrix}
\lambda^k\\
k\lambda^{k-1}\\
\binom{k}{2}\lambda^{k-2}\\
\binom{k}{3}\lambda^{k-3}
\end{pmatrix}.
\]
Note that the determinant of the matrix on the right-hand
side is $c_4^4$. Hence, if $c_4\neq 0$, the matrix is
invertible. Since multiplication by an invertible matrix
does not affect the complement property, following the
argument before Proposition \ref{pro: y}, we can reduce
the problem to investigating the complement property
for vectors of the form
\[
\begin{pmatrix}
\lambda^k\\
k\lambda^{k-1}\\
\binom{k}{2}\lambda^{k-2}\\
\binom{k}{3}\lambda^{k-3}
\end{pmatrix}.
\]

In general, suppose that $A=B^{-1}JB$, where
\[
J=\operatorname{diag}(J_1,\ldots,J_r)
\]
and $J_i$ is a Jordan block of size $m_i$ corresponding
to a nonzero real eigenvalue $\lambda_i$, where
$m_1+\cdots+m_r=d$. Also, suppose that
\[
Bb=
\begin{pmatrix}
b_1\\
\vdots\\
b_r
\end{pmatrix},
\qquad
b_i=
\begin{pmatrix}
c_{i,1}\\
\vdots\\
c_{i,m_i}
\end{pmatrix}.
\]

Following the argument above, we have
\[
J_i^k b_i=
C_i
\begin{pmatrix}
\lambda_i^k\\
k\lambda_i^{k-1}\\
\vdots\\
\binom{k}{m_i-1}\lambda_i^{k-m_i+1}
\end{pmatrix},
\]
where
\[
C_i=
\begin{pmatrix}
c_{i,1}&c_{i,2}&\cdots&c_{i,m_i}\\
c_{i,2}&c_{i,3}&\cdots&0\\
\vdots&\vdots&\iddots&\vdots\\
c_{i,m_i}&0&\cdots&0
\end{pmatrix}.
\]

Note that $C_i$ is invertible if and only if
$c_{i,m_i}\neq 0$. Hence, if $c_{i,m_i}\neq 0$ for
every $1\leq i\leq r$, following the argument before
Proposition \ref{pro: y}, the set
$\{A^k b:k\in K\}$ does phase retrieval if and only if
the set
\[
\left\{
\begin{pmatrix}
\lambda_1^k\\
k\lambda_1^{k-1}\\
\vdots\\
\binom{k}{m_1-1}\lambda_1^{k-m_1+1}\\
\vdots\\
\lambda_r^k\\
k\lambda_r^{k-1}\\
\vdots\\
\binom{k}{m_r-1}\lambda_r^{k-m_r+1}
\end{pmatrix}
:k\in K
\right\}
\]
does phase retrieval. Moreover, if $c_{i,m_i}=0$
for some $i$, then $\{A^k b:k\in K\}$ does not
span $\mathbb R^d$ and hence does not do phase
retrieval, regardless of how large $|K|$ is.

Following the observation above, if a subset of
$\{A^k b:k\in K\}$ does not span $\mathbb R^d$,
then there exist real polynomials $P_1,\ldots,P_r$,
not all zero, with $\deg(P_i)\leq m_i-1$ whenever
$P_i\neq 0$, such that the expression
\[
p(t)=\sum_{i=1}^r P_i(t)\lambda_i^t
\]
is zero for every exponent corresponding to that subset.

In \cite[Theorem 2]{absil2024strong}, it is shown that
a nonzero exponential polynomial of order $N$ with
distinct real exponents has at most $N-1$ real zeros. We recall that the order of $p(t)$ is defined as
$N=\sum_{P_i\neq 0}(\deg(P_i)+1)$.
Hence, if all $\lambda_i$'s are positive and distinct,
writing
\[
p(t)=\sum_{i=1}^r P_i(t)e^{t\ln\lambda_i},
\]
we conclude that $p(t)$ has at most $d-1$ real zeros,
since
\[
\sum_{P_i\neq 0}(\deg(P_i)+1)\leq
\sum_{i=1}^r m_i=d.
\]
Therefore, following the proof of Theorem \ref{thm: 3},
the set $\{A^k b:k\in K\}$ does phase retrieval whenever
$|K|\geq 2d-1$.

Moreover, if the $\lambda_i$'s are nonzero real numbers
of distinct absolute values, by splitting the integer
zeros of $p(t)$ into even and odd sets, we can apply
the same result to the expressions
\[
\sum_{i=1}^r P_i(t)|\lambda_i|^t
\]
and
\[
\sum_{i=1}^r \operatorname{sgn}(\lambda_i)
P_i(t)|\lambda_i|^t.
\]
Each expression has at most $d-1$ real zeros. Hence,
$p(t)$ has at most $2d-2$ integer zeros. Following the
argument in the proof of Theorem \ref{thm: 6}, we obtain
the sufficient bound $4d-3$.

However, Dreibelbis showed in his doctoral dissertation
\cite[Lemma 2.2.5]{dreibelbis2010bounding} that the number
of integer zeros of a polynomial-exponential sum of
order $N\geq 2$ with nonzero real bases of distinct
absolute values is at most $2N-3$. This allows us to
improve the bound above to $4d-5$ and obtain a
generalization of Theorem \ref{thm: 8} as follows.

\begin{theorem}\label{thm: jordan}
Suppose that $A\in\mathbb R^{d\times d}$ has a Jordan
decomposition $A=B^{-1}JB$, where
$J=\operatorname{diag}(J_1,\ldots,J_r)$ and $J_i$
is a Jordan block of size $m_i$ corresponding to a
nonzero real eigenvalue $\lambda_i$. Assume that the
$\lambda_i$'s have distinct absolute values and that
$c_{i,m_i}\neq 0$ for every $1\leq i\leq r$.

Then the set $\{A^k b:k\in K\}$ does phase retrieval
whenever $|K|\geq 4d-5$, where $K$ is a finite subset
of $\mathbb N\cup\{0\}$. Moreover, if $c_{i,m_i}=0$
for some $i$, the set does not do phase retrieval
regardless of how large $|K|$ is. Furthermore, phase retrieval is impossible if two distinct Jordan blocks correspond to eigenvalues with the same absolute value.
\end{theorem}

\begin{proof}
Consider a partition of $K$. Since $|K|\geq 4d-5$,
one of the subsets, say $K_1$, has at least $2d-2$
elements. If $\{A^k b:k\in K_1\}$ does not span
$\mathbb R^d$, then there exist real polynomials
$P_1,\ldots,P_r$, not all zero, such that
\[
p(t)=\sum_{i=1}^r P_i(t)\lambda_i^t
\]
has at least $2d-2$ integer zeros. However, the order
of this expression is at most $d$. If its order is
at least two, this contradicts
\cite[Lemma 2.2.5]{dreibelbis2010bounding}.
If its order is one, it has no integer zeros.

Hence, the complement property is satisfied.
The second part follows from the observation preceding
the theorem. 

Moreover, mimicking the arguments used in Theorems \ref{thm; 2} and \ref{thm: 5}, we conclude that phase retrieval is impossible if two different Jordan blocks correspond to eigenvalues with the same absolute value.
\end{proof}

Note that the bound obtained in Theorem \ref{thm: jordan}
is also sharp, since the class of matrices considered
in this theorem includes the diagonalizable matrices
in Theorem \ref{thm: sharp}.

\section*{Acknowledgments and Disclaimer}

This note originated from a reading course advised by Prof. K. Kornelson at the University of Oklahoma during the spring and summer of 2025, where the author encountered phase retrieval and norm retrieval problems for the first time. That being said, the author sincerely thanks Prof. K. Kornelson for her continued support and helpful discussions.  Although this note was independently written by the author, the author acknowledges that some of the results presented here, especially the preliminary section, could overlap with existing results in the literature, particularly those in \cite{aldroubi2020phaseless} and \cite{beinert2021polarization}. However, the author would like to include and retain this section to have a clear pathway for establishing the sharpness theorem. 

The author also thanks Prof. J. A. Ch\'avez-Dom\'inguez for helpful suggestions and reading the initial draft.

The author also thanks Fedor Petrov for the construction of an example in the online discussion. 

To write this note, ChatGPT Plus was used for language editing and assistance with \LaTeX{}  formatting and references, as well as polishing the proof idea for Theorem \ref{thm: sharp}.

\bibliography{references}
\bibliographystyle{amsalpha}

\end{document}